\documentclass[lettersize,journal]{IEEEtran}

\usepackage[utf8]{inputenc}
\usepackage[T1]{fontenc}
\usepackage{amsmath,amssymb}
\usepackage{graphicx}
\usepackage{xcolor}
\usepackage{array}
\usepackage{multirow}
\usepackage{verbatim}
\usepackage{enumitem}
\usepackage{textcomp}
\usepackage{xspace}
\usepackage{pifont}
\usepackage{diagbox}
\usepackage{threeparttable}
\usepackage{tabularray}
\usepackage{subcaption}
\usepackage{stfloats}
\usepackage[most]{tcolorbox}
\usepackage[linesnumbered,ruled,vlined]{algorithm2e}
\usepackage{listings}
\usepackage{cite}
\usepackage{url}
\usepackage{balance}

\newcommand{\cmark}{\ding{51}}
\newcommand{\xmark}{\ding{55}}
\newcommand{\todo}[1]{\textcolor{red}{\textbf{[TODO: #1]}}}

\SetCommentSty{mycommfont}
\SetKwInput{KwInput}{Input}
\SetKwInput{KwOutput}{Output}

\def\BibTeX{{\rm B\kern-.05em{\sc i\kern-.025em b}\kern-.08em
    T\kern-.1667em\lower.7ex\hbox{E}\kern-.125emX}}
\definecolor{codegray}{rgb}{0.5,0.5,0.5}
\definecolor{codepurple}{rgb}{0.58,0,0.82}
\lstdefinestyle{myStyle1}{
    commentstyle=\color{cyan},
    keywordstyle=\color{magenta},
    numberstyle=\tiny\color{codegray},
    stringstyle=\color{codepurple},
    basicstyle=\ttfamily\scriptsize,
    breakatwhitespace=false,
    breaklines=true,
    captionpos=b,
    otherkeywords={NULL,atof,Serial.available,Serial.read,size,def},
    keepspaces=true,
    numbers=left,
    identifierstyle=\color{black},
    numbersep=5pt,
    showspaces=false,
    showstringspaces=false,
    showtabs=false,
    tabsize=1,
}
\begin{document}

\title{Enacting Authenticated-OCI in WPA2, can you KRACK?}

\author{Anand~Agrawal,
        Ashlin~Chirakkal,
        Urbi~Chatterjee,
        Sudipta~Chattopadhyay,
        Jianying~Zhou,
        and~Rajib~Ranjan~Maiti%
\IEEEcompsocitemizethanks{\IEEEcompsocthanksitem A. Agrawal and J. Zhou are with the Singapore University of Technology and Design, Singapore.\protect\\
E-mail: \{agrawal\_anand, jianying\_zhou\}@sutd.edu.sg
\IEEEcompsocthanksitem A. Chirakkal is with Visa Inc. 
E-mail: ashlinchirakkal@gmail.com
\IEEEcompsocthanksitem R. R. Maiti is with BITS Pilani, Hyderabad Campus, India.\protect \\ Email: rajibrm@hyderabad.bits-pilani.ac.in
\IEEEcompsocthanksitem U. Chatterjee is with IIT Kanpur, India.\protect E-mail: urbi.ism@gmail.com
\IEEEcompsocthanksitem S. Chattopadhyay is with the University of Missouri, Kansas City, USA.\protect\\
E-mail: sudiptac@ieee.org}%
\thanks{Manuscript received XX XX, 2026; revised XX XX, 2026.}}


\maketitle
\begin{abstract}
The WPA2 security protocol suite in Wi-Fi suffers from an attack called Key Reinstallation Attack (KRACK) since 2017 and its severity has led to the proposal of a new security protocol suite, called WPA3. 
However, WPA3 may also suffer KRACK due to a vulnerability in its DragonFly authentication mechanism.  
KRACK exploits a vulnerability (\emph{CVE-2017-13077}) in which a repetition of \emph{M3} in the 4-way handshake (4WH) by a channel-based MitM attacker causes the supplicant, i.e., Wi-Fi client, to install a known pairwise transient key (PTK). 
In this paper, we address the problem of KRACK by including authenticated operating channel information (A-OCI) in 4WH. A-OCI includes three pieces of information: a signature, the operating channel frequency, and the operating channel number. 
These elements, totaling 23 bytes, are contained within the Robust Security Network (RSN) field that has capacity of up to 256 bytes in  packets of 4WH. 
We implement our proposed solution in the existing code base of WPA2, and rebuild and update the executable of \textit{hostapd} and \textit{wpa\_supplicant} v2.9 in Ubuntu 20.04. 
To verify and validate, we first ensured that the existing libraries are sufficient, and then 
confirm the presence of updated RSN information in the 4WH messages in Wi-Fi traffic. 
Further, we modify an existing automatic formal verification framework of WPA2 in Tamarin prover, and show that, unlike state-of-the-art, our proposed solution satisfies the integrity of i) operating channel, ii) nonce, and iii) authentication in the handshake. 
Moreover, using a Wi-Fi fuzzer, called Greyhound, we show that the updated WPA2 supplicant is  
robust to the attacks related to KRACK. 
Finally, we analytically show that our proposed solution can satisfy the recently proposed amendments in WPA3, i.e., protected management frame (PMF) and operating channel validation (OCV), yet does not require to adopt WPA3 in legacy devices, which is a challenging task.
\end{abstract}



\section{Introduction}\label{sec:intro}

Wi-Fi (IEEE 802.11) has seen significant global growth in adoption ~\cite{cisco_report, Gartner_report, future_market}, accelerated due to proliferation of IoT devices, making the security of Wi-Fi networks an active and consequential research concern. 
WPA2 (IEEE 802.11i) remains the dominant security protocol suite in commercial Wi-Fi deployments. 
In 2017, a critical vulnerability, reported as \emph{CVE-2017-13077}, was exploited by the Key Reinstallation Attack (KRACK) \cite{vanhoefCCS2017}, exposing a fundamental flaw in WPA2's 4-Way Handshake (4WH). 
Specifically, a channel-based Man-in-the-Middle (Ch-MitM) attacker can replay the third handshake message (\emph{M3}), causing the client (supplicant) to reinstall a previously used Pairwise Transient Key (PTK), thereby undermining the confidentiality of all subsequent data transmissions. 
The Ch-MitM \cite{usenixmathymultichannel2016,THANKAPPAN2022118401, acsacmitm2014}  attack is made possible through unsolicited Channel Switching Announcements (CSA), which neither the access point nor the client has any mechanism to validate.

The core problem is that the PTK derivation in 4WH incorporates no operating channel information making the protocol structurally blind to channel manipulation. 
Because the problem is embedded in the WPA2 standard itself, rather than in any specific implementation, Wi-Fi Alliance has proposed WPA3 as its successor, but adoption is slow \cite{wpa3market1,wpa3adoption}, no formal migration guidelines exist, and recent research has shown that WPA3's DragonFly \cite{wpa3dragonfly} (detailed in Section \ref{sec:dragon}) authentication can itself suffer KRACK-like attacks necessitating further amendments such as Operating Channel Validation (OCV) \cite{wpa3ocv}. Developing a prevention strategy within WPA2 is technically challenging because any solution must integrate cleanly into the existing handshake state machine, preserve compatibility with the RSN Information Element (RSNIE) structure, and provide authenticity over channel information, all without introducing external dependencies or requiring WPA3 certification \cite{WPA3cert}.

\begin{figure}[!t]
    \centering
    \includegraphics[width=\linewidth]{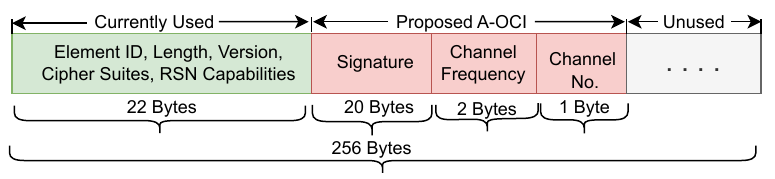}
    \caption{RSN Information Element Frame Format.}
    \label{fig:rsn}
\end{figure}

This paper proposes Authenticated Operating Channel Information (A-OCI) (depicted in Figure \ref{fig:rsn}), a 23-byte extension appended to RSNIE of WPA2 handshake packets. 
A-OCI encodes a 20-byte signature, a 2-byte channel frequency, and a 1-byte channel number, expanding the RSNIE from existing 22 bytes to updated 45 bytes (well within its 256-byte capacity). 
By binding A-OCI directly into each message of 4WH, any attempt by an attacker to replay \emph{M3} across a different channel can be detected and rejected. 
The solution is implemented in the existing \texttt{hostapd} and \texttt{wpa\_supplicant} v2.9 codebase, formally verified using the Tamarin prover \cite{cremers2013tamarin}, and validated for robustness against KRACK-related fuzzing using the Greyhound \cite{greyhoundTDSC2020} Wi-Fi fuzzer.

Existing approaches ~\cite{agrawal2023checkshake, anandCodaspy2022, springerSTM2020rajiv, casusenix2020} to KRACK include either detect the attack using third-party monitoring devices, or prevent it by migrating to WPA3, specifically through WPA3's OCV amendment \cite{wpa3ocv, OCVWisec2018}. 
Unlike detection-based methods, our solution is preventive and requires no additional hardware. 
Unlike the WPA3-based OCV approach, our solution operates entirely within the WPA2 protocol suite, requiring no new certification process and no migration to WPA3. 
Crucially, our solution is also analytically shown to be in-line
with WPA3's Protected Management Frame (PMF) \cite{pmfstandard} and OCV amendments, meaning the devices using our solution can prevent downgrade attack \cite{wpa3dragonfly} in WPA3. 
Our contributions are summarized as follows:

\begin{enumerate}
\item \textit{In-standard KRACK Mitigation:} We propose a standards-compliant defense against KRACK by adding \emph{23-byte A-OCI} in RSNIE field in 4WH messages in WPA2. 

\item \textit{Minimal Implementation Overhead:}
The solution requires to add only \emph{9 lines in supplicant code (wpa.c)} and \emph{8 lines in  authenticator code (wpa\_auth.c)}. 
It executes HMAC-SHA1() for exactly one extra time on each side, resulting in negligible runtime overhead and no new dependencies.

\item \textit{Empirical Validation via Traffic Inspection:}
A-OCI is shown in RSNIE during 4WH through Wi-Fi traffic inspection, and \emph{deauthentication} frames to abort 4WH if A-OCI is missing, empirically validating A-OCI enforcement. 

\item \textit{Formal Verification using Tamarin \cite{cremers2013tamarin}:}
Updated the existing framework with \emph{9 rules and 8 lemmas} so that A-OCI can preserve PTK/PMK secrecy, nonce integrity, message authenticity, and operating channel integrity.  

\item \textit{Fuzzing Updated Supplicant:}
Resilience of updated supplicant to KRACK-related attacks is demonstrated using \emph{Greyhound}\cite{greyhoundTDSC2020} fuzzer, whereas legacy supplicant still suffers \emph{CVE-2017-13077}.

\end{enumerate}


The paper is organized as follows. Section \ref{sec:background} describes the state machines of the Supplicant and Authenticator, and Section \ref{sec:system_modeling} discusses the system \& attacker models. The proposed A-OCI scheme is presented in Section \ref{sec:prov}, with experimental setup and results in Section \ref{sec:exp_Setup} and formal verification in Section \ref{sec:formal_ana}. Sections \ref{sec:discus}, \ref{sec:rel_wrk}, and \ref{sec:conclusion} cover feasibility discussion, related work, and conclusion, respectively.

\begin{figure*}[!t]
\centering
\begin{subfigure}{0.50\textwidth}
    \includegraphics[width=\linewidth, height=5in]{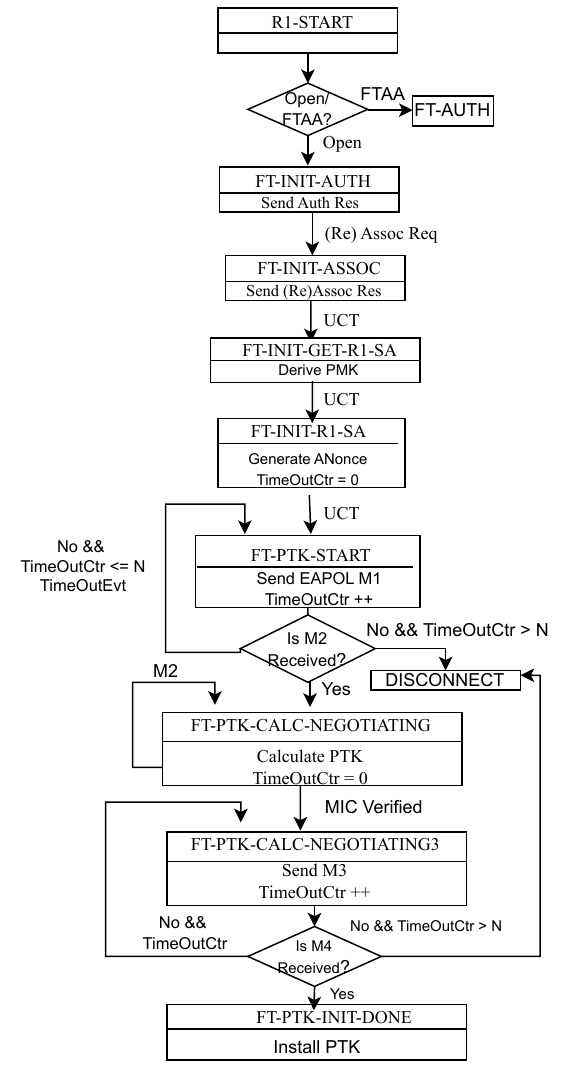}
    \caption{AP's state machine for secure Handshake.}
    \label{fig:AP_SM}
\end{subfigure}~
\begin{subfigure}{0.50\textwidth}
\includegraphics[width=\linewidth, height=5in]{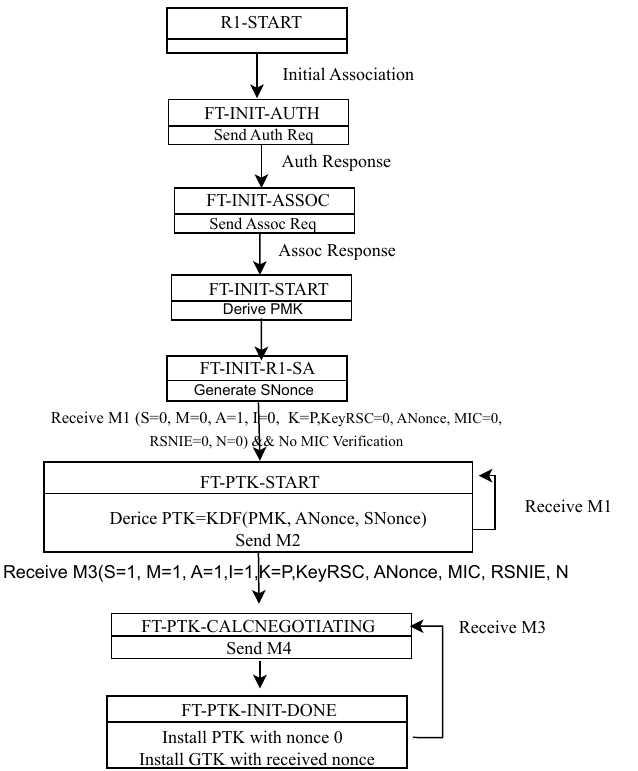}
    \caption{Supplicant's state machine for secure Handshake.}
    \label{fig:STA_SM}
\end{subfigure}
\caption{State machines of (a) supplicant and (b) authenticator that establish secure Wi-Fi connection.}
\label{fig:sm}
\end{figure*}

\section{State Machines in WPA2}
\label{sec:background}
This section briefly describes the state machines of supplicant and  authenticator in connection to the derivation of key elements in WPA2, a basis to follow the work in this paper. 

\subsection{Probing State Machine of Authenticator }
\label{sec:state_machines}

According to IEEE 802.11-2016 standard \cite{ieee2016standard}, an authenticator executes Fast Transition protocol Authentication Algorithms (FTAA) to accomplish an authentication process when requested by a supplicant. 
Figure \ref{fig:AP_SM} shows a simplified version of the state machine representing FTAA. 
The state machine begins with \emph{R1-START} state, the authenticator waits for an authentication request from a supplicant in this state. Such a request is indicated by \emph{MLME-AUTHENTICATE.indication()} that suggests the kind of parameters expected from the supplicant. The state machine checks if \emph{AuthenticationType} is \emph{Open} or \emph{FTAA}. 
If so, then it prepares a response,  indicated by the primitive \emph{MLME-AUTHENITCATE.response ()} (as specified in Section $\oint$ 6.3.5.5.2 in \cite{ieee2016standard}). 
Notably, \emph{ResultCode} parameter in the response can contain any of  108 codes (as specified in Section $\oint$ 9.4.1.9 in \cite{ieee2016standard}), one of them is SUCCESS which we consider to continue with the state machine. 
Several of the parameters in both authentication request and response are optional, leaving certain scopes for the vendors. 
The \emph{resultcode} as SUCCESS within the authentication response frame causes the state transition to FT-INIT-AUTH; otherwise it transmits an authentication response frame with an appropriate \emph{resultcode} being in R1-START state.

In \emph{FT-INIT-AUTH} state, the authenticator waits to receive an association request, indicated by the primitive MLME-ASSOCIATE.requ-est(). 
Only \emph{RSN} parameters specify the fields related to the cipher suite, indicating the preferences related to pairwise ciphersuite, authentication key management (AKM) suite, and a list of pair-wise master key identifiers (PMKIDs). 
Additionally, \emph{supported Channels} specifies the preferred channel that the supplicant wishes to continue if the authenticator provides that option possibly in a beacon frame. 
The authenticator sends the response using MLME-ASSOCIATE.response() (specified in Section $\oint$ 6.3.7.5.2 in \cite{ieee2016standard}). 
After verification, the authenticator prepares and sends a response indicating the result of the verification in the parameter \emph{ResultCode} using  MLME-ASSOCIATE.response(). 
We consider \emph{ResultCode} as SUCCESS to continue with the state machine, i.e., the state machine transits to FT-INIT-ASSOC state after sending the association response frame. 
The state machine then unconditionally transits (UCT) to FT-INIT-GET-R1-SA state; in this state, 256-bit pairwise master key (PMK) is derived based on the RSN parameters received in association request along with its own parameters (details in Section \ref{sec:derPMK}).
Once PMK is derived, the state machine unconditionally transits to FT-INIT-R1-SA state; in this state, 256-bit authenticator nonce, i.e., ANonce, is calculated by calling a pseudorandom function, i.e., PRF-256(Random number, “Init Counter”, Local MAC Address || Time) (specified in Section $\oint$ 12.7.5 \cite{ieee2016standard}), and the time-out counter is reset. 

Then, it unconditionally transits to the FT-PTK-START state; in this state, a 4WH is initiated provided PMK and ANonce are already present  
(specified in Section $\oint$ 4.10.3.2 in \cite{ieee2016standard}). 
In 4WH, the first message, i.e., \emph{M1}  is prepared consisting of ten main parameters as: i) \emph{S} - is key exchange complete? ii) \emph{M} - is MIC available? iii) \emph{A} - is acknowledgment required? iv) \emph{I} - is installed? v) \emph{K} - key type, vi) \emph{KeyRSC} - is it Key RSC? vii) \emph{ANonce/Snonce} - is authenticator or supplicant nonce? viii) \emph{MIC} - message integrity code, ix) \emph{RSNIE} - RSN information element, and x) \emph{N} - index of group temporal key (GTK). 
For example, M1(0, 0, 1, 0, P, 0, ANonce, 0, 0, 0) indicates the respective values of ten parameters in \emph{M1} specifying key exchange is not completed, MIC is not available, and so on. 
After sending \emph{M1}, \textit{TimeOutCtr} keeps incrementing till Message \emph{M2} is not received or it time outs.


Assuming M2(0, 1, 0, 0, P, 0, SNonce, MIC, RSNIE, 0) is received within time limit, the state machine transits to FT-PTK-CALC-NEGOTIATING state. Note that \emph{M2} carries SNonce and an MIC for the first time so that the integrity of \emph{M2} may be checked, and 0 in the last parameter indicates that the handshake is not for GTK. 
In this state, the authenticator calculates PTK (detailed in Section \ref{sec:derPTK}), and the \textit{TimeOutCtr} is reset. 
Assuming \emph{MIC} is valid, the state machine transits to FT-PTK-CALC-NEGOTIATING3 state and sends M3(1,1,1,1,P,KeyRSC, ANonce, MIC, RSNIE, N) indicating that the initial key exchange is completed (i.e., S=1), ACK is required for \emph{M3} (i.e., A=1), and information about PTK is ready (i.e., KeyRSC is present), and \emph{M3} is protected with MIC (i.e., MIC is present). 
Though PTK is calculated, it is stored in a temporal PTK (TPTK), until message 4 \emph{M4} is received. 
Assuming M4(1, 1, 0, 0, P, 0, 0, MIC, 0, 0) is received within time limit, the state machine transits to the FT-PTK-INIT-DONE state. 
Through \emph{M4}, the authenticator is informed that the supplicant has completed key exchange (S=1), and the integrity of \emph{M4} can be checked using MIC within it.

\subsection{Probing State Machine of Supplicant}
Similar to authenticator, the state machine of supplicant starts with R1-START. 
When \emph{initial association} is indicated, the state machine transits to FT-INIT-AUTH state and sends out an authentication request using the primitive MLME-AUTHENTICATE.request() specifying that the supplicant wishes to use \emph{Open System authentication} via the \emph{AuthenticationType} parameter. 
Assuming that authentication response with \emph{ResultCode} as SUCCESS is received using the primitive MLME-AUTHENTICATE.confirm(), the state machine transits to FT-INIT-ASSOC state. 
In this state, the state machine transmits an association/(re)association request using the primitive MLME-ASSOCIATE-.request() specifying the preferences like \emph{supported channel} and RSN parameters. 

Letting an association response having \emph{ResultCode} as  SUCCESS is received using the primitive MLME-ASSOCIATE.confirm(), it transits to FT-INIT-START state. 
In this state, it derives 256-bit PMK (detailed in Section \ref{sec:derPMK}). Then, it unconditionally transits to FT-INIT-R1-SA state and calculates 256-bit SNonce using a pseudo-random function, i.e., PRF-256(Random number, “Init Counter”, Local MAC Address || Time), and waits for \emph{M1}. 

Upon receiving \emph{M1}, the state machine enters into the FT-PTK-START state and then calculates PTK using prf-x(), where ANonce is a parameter, and stores it in TPTK (detailed in Section \ref{sec:derPTK}). 
In this state, it transmits M2(0, 1, 0, 0, P, 0, SNonce, MIC, RSNIE, 0) providing MIC calculated using HMAC-SHA1(), and waits for \emph{M3}. 

Once \emph{M3} is received, it transits to the FT-PTK-CALC-NEGOTIAT-ING state, if MIC verification is successful. 
\emph{M3} also indicates at the supplicant that the authenticator now has derived PTK and stored it in TPTK. 
So, the supplicant transmits M4 and unconditionally transits to FT-PTK-INIT-DONE state.
In this state, TPTK is transferred to PTK (\textit{this is called as PTK installed}), and \emph{nonce} is assigned 0 which is then used as an initialization vector (IV) in the subsequent data encryption suite. 
Thus, every time a 4WH is completed, both a new \emph{PTK} and a \emph{nonce} are freshly generated.

Note that due to the repeated \emph{M3} and unconditional transition to FT-PTK-INIT-DONE state, the supplicant gets  \emph{nonce} as 0 which is exploited in the attacks like KRACK \cite{vanhoefCCS2017}. 
Basically, the attacker repeatedly injects  \emph{M3} causing the supplicant to keep using  \emph{nonce} as 0 and the attacker can now decrypt the encrypted data packets from the supplicant using this \emph{nonce}.

\section{Characteristics of KRACK}
\label{sec:sig_krack}
KRACK is a combination of several attacks, e.g., Ch-MitM, evil twin, replay, crafted packet injection, de-authentication, and jamming attacks on 4WH. 
The attacker forces a supplicant to switch the operating channel, possibly by injecting forged channel-switching announcements, to the one that the evil twin AP is set; denote this channel as rogue channel. 
And, the attacker impersonates the supplicant on the channel that the actual AP is operating; denote this channel as real channel. 
So, the attacker impersonates both the AP and the supplicant on two different channels. 
Such a setting allows the attacker to replicate any arbitrary Wi-Fi packet on either channel. 
This attack basically exploits the vulnerability (CVE-2017-13077) that a supplicant re-initializes the \emph{nonce} to 0 when \emph{M3} is replicated on the rogue channel (for details follow  \cite{agrawal2023checkshake}). 

Listing \ref{lst:listing-cpp-krack} shows a simplified version of the flow of actions to launch KRACK \cite{krackscripts}. 
In the \emph{KRACKAttack} class, three main functions, namely \emph{send\_csa\_beacon(), handle\_to\_client\_pairwise() and handle\_from\_client\_pairwise()},  are invoked from \emph{run()} to launch the attack. \emph{send\_csa\_beacon()} function injects on the real channel a beacon frame specifying the rogue channel; the client is expected to catch it and change its channel to the rogue channel.  \emph{handle\_to\_client\_pairwise()} function stores \emph{M1} and two unique \emph{M3}s in two lists, that has been sniffed on real channel, and then transmits on rogue channel a sequence <\emph{M3}, \emph{M1},  \emph{M3}> to provide an impression to the supplicant that a new handshake has been initiated by the real AP; thus attempting to launch Ch-MitM. \emph{handle\_from\_client\_pairwise()} function checks if a message received on the rogue channel from the client reuses a known PTK. If so, then it further checks if the corresponding \emph{keystream} is matched with an old \emph{keystream}. 
If so, then the script reports that KRACK is successful. 
Alternately, if \emph{keystream} is new, then it is stored for future use. \\

\begin{lstlisting}[caption= Code Snippet in Python to launch KRACK., label={lst:listing-cpp-krack}, frame=tb, language=C++]
class KRAckAttack():
	def send_csa_beacon(self, numbeacons=1):
		csabeacon = append_csa(beacon, rogue_channel, 1)
		self.sock_real.send(csabeacon)
		log(STATUS, "Injected CSA beacon pairs")
	def handle_to_client_pairwise(self, client, p):
		eapolnum = get_eapol_msgnum(p)
		if eapolnum == 1 and gotMitm:
			log(DEBUG, "Storing M1"),client.store_msg1(p)
		else if eapolnum == 3 and gotMitm:
			client.add_if_new_msg3(p)
			if len(client.msg3s) >= 2:
				log("Got 2nd unique M3 => Performing KRACK")
				pkt_list = client.msg3s
				p = set_replaynum(client.msg1, get_replaynum)
				pkt_list.insert(1, p)
				for p in pkt_list: self.sock_rogue.send(p)
				client.msg3s = [] 
				client.attack_start()
	def handle_from_client_pairwise(self, client, p):
		if client.is_iv_reused():
			keystream = xorstr(plaintext_M4, encrypted_M4)
			if keystream == client.get_keystream():
				log("SUCCESS! Nonce reuse detected...")
				self.hostapd_add_allzero_client(client)
		client.save_iv_keystream(keystream)
	def run():
		send_csa_beacon(numbeacons)
		handle_to_client_pairwise(client, p)
		handle_from_client_pairwise(client, p)
if __name__ == "__main__":
	attack = KRAckAttack(nic_real_mon, nic_rogue_ap, nic_rogue_mon, ssid, target, continuous_csa)
	attack.run()


\end{lstlisting}

\begin{figure}[htbp]
\centerline{\includegraphics[width=\linewidth]{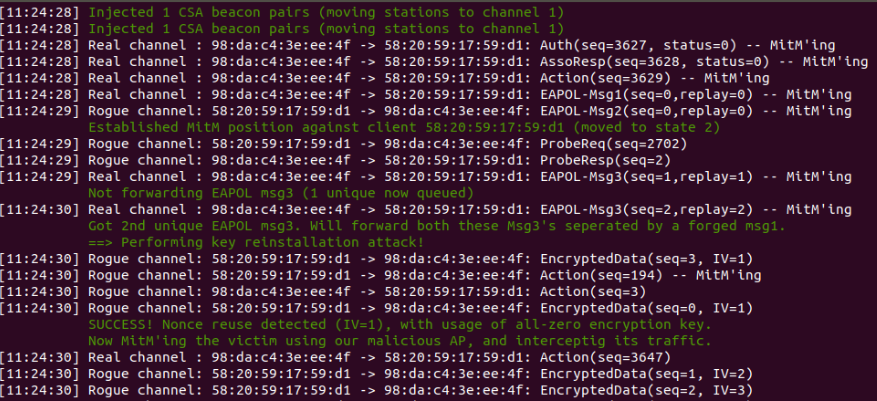}}
\caption{Execution report of KRACK script.}
\label{fig:KRACKflow}
\end{figure}


We have run this attack script and captured the corresponding Wi-Fi traffic. 
It requires three Wi-Fi adapters to run in different modes; one with managed mode acting as a supplicant, second with master mode acting as an authenticator and third with monitor mode for sniffing on two channels (rogue and real) to capture traffic.
Figure \ref{fig:KRACKflow} shows a snap of  diagnostic output in the attacker's terminal as a result of executing the attack script. 
Executing this script for a limited number of times may not result in a successful attack; on an average, a single execution takes about  6.8s. The attack starts by injecting two beacon frames, then obtaining the MitM position, followed by forwarding \emph{M3} and finally showing success in detecting a \emph{nonce} reuse. The important state transitions and events are highlighted in green.


\section{System and Attacker Model}
\label{sec:system_modeling}
\begin{figure}[!t]
\centerline{\includegraphics[width=0.7\linewidth]{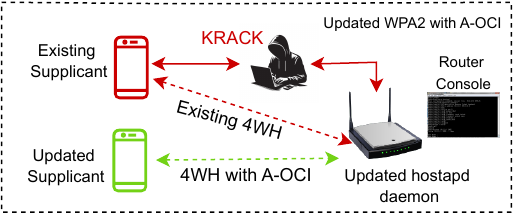}}
\caption{System and Attacker Model.}
\label{fig:sysmodel}
\end{figure}

We envision a system consisting of a number of Wi-Fi hosts together with a Wi-Fi AP, as shown in Figure \ref{fig:sysmodel}. The AP is configured to use WPA2 protocol suite so that every host can establish a secure Wi-Fi connection by executing 4WH. 
We consider that a host, like a Laptop or desktop or an AP,  executes \emph{hostapd} daemon and hence acts as an authenticator. And, another host, like a smartphone or laptop, executes a Wi-Fi client program and hence acts as a supplicant. 
The supplicant initiates a Wi-Fi connection establishment by sending authentication request frame to the authenticator. 
The authenticator is configured to use WPA2 protocol suite and hence the supplicant agrees to use the same protocol to ensure a secure connection establishment.  
We consider that a defender, a network administrator, would ensure both the authenticator and supplicant to execute our proposed and updated \emph{hostapd} and supplicant programs in the respective Wi-Fi stations.

In the attack model, an attacker is physically placed within the coverage area of the authenticator and capable of actively attacking a pair of Wi-Fi stations.
We assume that the attacker has a wide range of capabilities, where it works based on the well-known Dolev-Yao attacker model \cite{dolevyaomodel}. 
In particular, it can overhear, intercept, and generate any arbitrary Wi-Fi frames leading to launch attacks like KRACK exploiting CVE-2017-13077. 
By such capabilities, an attacker can launch Ch-MitM, possibly by jamming the real channel, advertising the beacon being \emph{eviltwin}, and offering a high signal strength on the rogue channel \cite{NDSSjamming2013}. 
The attacker can also transmit the channel-switching announcement frame from the \emph{evil twin} so that the supplicant can be tricked to change its current operating channel. 
Essentially, the attacker has the capability to act as a legitimate authenticator on the rogue channel and as a legitimate supplicant on the real channel. 
It can receive on the real channel a legitimate Wi-Fi frame and selectively replicate that on the rogue channel and vice versa.

\section{Our Proposed Solution}
\label{sec:prov}
In this section, we provide the details of the derivation of key elements used in WPA2 security protocol suite, the parameters used to derive them, and our proposed solution to prevent the attacks like KRACK (detailed in Section \ref{sec:sig_krack}) on 4WH. Then, we provide the details of the implementation of our proposed solution in the legacy code of both supplicant and authenticator.

\subsection{Derivation and Distribution of PMK}
\label{sec:derPMK}
A 256-bit Pairwise Master Key (PMK) is computed using KDF(SSID, PSK, Len(PSK), HMAC-SHA1), where KDF() is a password-based key derivation function, SSID is the SSID of authenticator, PSK is pre-shared key, len() returns the length of PSK, and HMAC-SHA1 indicates the hash-based message authentication function. PSK is conventionally derived from the Wi-Fi password. 
Hence, PMK remains unchanged for any supplicant as long as the authenticator uses the same SSID and password. 
Both the supplicant and the authenticator use KDF() to derive the same set of PMKs. 
The supplicant sends certain parameters in association request using RSN field, so that the authenticator can compute a list of PMKs (see Section \ref{sec:state_machines}).
Then, the authenticator sends a PMKID in \emph{M1}, so that the supplicant picks up the correct PMK from the list of PMKs (as specified in $\oint$ 5.9.5 in \cite{ieeestandardammendemnt6}). 
Note that, based on the type of Wi-Fi network, KDF() takes PSK as a parameter in WPA-Personal, whereas it takes "AAA" (Authentication, Authorization, and Accounting) key or "MSK" (Master Shared key) in WPA-Enterprise.

\subsection{Derivation and Distribution of PTK}
\label{sec:derPTK}
The derivation of PTK depends on ANonce and SNonce. 
ANonce is provided by the authenticator via M1(S=0, M=0, A=1, I=0, K=P, KeyRSC=0, \texttt{ANonce}, MIC=0, RSNIE=0, GTK=0), (these parameters are detailed in Section \ref{sec:state_machines}). 
In particular, M=0 and MIC=0 in \emph{M1} indicates that the authenticator has not yet derived PTK. 
On receiving \emph{M1}, the supplicant derives PTK as \emph{PTK = PRF-X(PMK, “Pairwise key expansion”, Min(AA,SPA) || Max(AA,SPA) ||
Min(ANonce,SNonce) || Max(ANonce,SNonce))}, where \emph{X} in \emph{PRF-X} is either 512 for TKIP or 384 for CCMP denoting the number of bits in the output, "Pairwise Key Expansion" is a constant string, \emph{AA} and \emph{SPA} denote the MAC addresses of authenticator and supplicant respectively, \emph{Min()} and \emph{Max()} are the function to find minimum and maximum of two parameters. 
Once computed, PTK is partitioned into chunks to obtain 128-bit Key Confirmation Key (KCK), 128-bit Key Encryption Key (KEK) and 256-bit Temporal Key (TK) in TKIP (or 128-bit TK in CCMP). Then, KCK is used to derive MIC as \texttt{MIC = HMAC-SHA1(KCK, payload)}, and this MIC is present in   \emph{M2}, \emph{M3} and \emph{M4} (specified in both $\oint$ 8.5.1.2 in \cite{ieeestandardammendemnt6} and  $\oint$ 12.7.6.3 in \cite{ieee2016standard}). 
And, KEK is used to encrypt the values in the key data field in \emph{M3} and \emph{M4}. 
But, TK is not used in 4WH; it is used for integrity checks and encryption in MAC service data units (MSDUs).

\subsection{Proposed Modification in WPA2 Protocol}
\label{sec:pro_scheme}

\begin{figure}[!t]
\centerline{\includegraphics[width=0.8\linewidth]{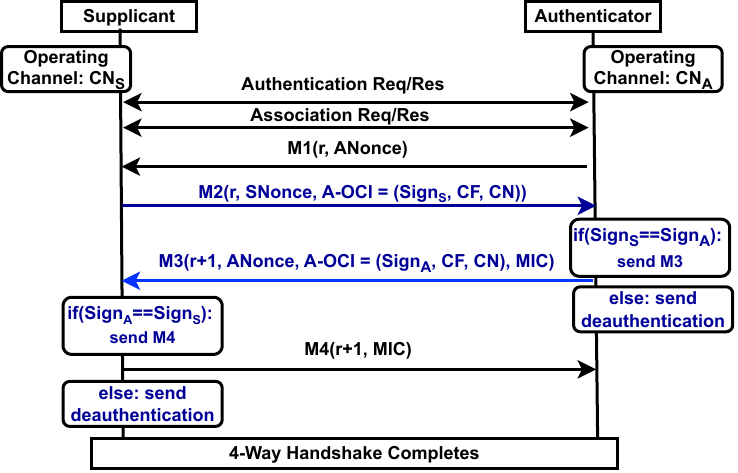}}
\caption{Proposed update (in blue) in 4WH}
\label{fig:seqKRACK}
\end{figure} 

We propose to use three more pieces of information, namely a 160-bit signature (Sign), a 16-bit Channel frequency (CF), and an 8-bit channel number (CN), as part of the WPA Key data field in M2, M3 and M4; the exact frames carrying these information are shown in Figure \ref{fig:seqKRACK}. 
In other words, the authenticated operating channel information (A-OCI) is tuple of three data values,  i.e., $A\text - OCI = (Sign, CF, CN)$. 
At the supplicant, Sign $Sign_S$ is computed as  
$Sign_S = HMAC\text -SHA1(PTK_S||ANonce||SNonce||CF_S || CN_S)$, where $PTK_S$, $CF_S$, and $CN_S$ are the PTK, channel frequency, and channel number respectively. 
Note that \emph{HMAC-SHA1()} is already available and used at both the supplicant and the authenticator to derive PTK. 
At the authenticator, the signature is verified on receiving \emph{M2} to check if the supplicant is on the same channel by recomputing the Sign $Sign_A$ as $Sign_A = HMAC\text -SHA1(PTK_A||ANonce||SNonce||CF_A|| CN_A)$, where $PTK_A$, $CF_A$ and $CN_A$ are the PTK, channel frequency, and channel number respectively. 
If the verification fail, i.e., $Sign_S \neq Sign_A$, then the authenticator does not send \emph{M3}, instead, it transmits a \emph{deauth} frame which is optionally authenticated A-OCI. Similarly, if A-OCI in M3 is not valid at the supplicant, then it does not send M4, and hence the supplicant is protected from being victim of attacks like KRACK.

\subsection{Informal Analysis of  Proposed Solution}
After transmitting \emph{M2}, the supplicant can receive \emph{M3} in two scenarios. 
First, the verification at the authenticator has been successful and hence continuing the 4-way handshake. 
Second, an adversary has either replayed an old \emph{M3} (containing all the correct values, except old ANonce and SNonce), or injects a crafted \emph{M3} as M3(1, 1, 1, 1, P, KeyRSC, ANonce, MIC, RSNIE, N), where \emph{ANonce} can be obtained from \emph{M1}, and \emph{KeyRSC}, \emph{RSNIE}, and \emph{N} from the old trace.  
In former case, \emph{M3} contains old \emph{ANonce} and \emph{SNonce}, and in the later case, \emph{M3} contains a forged \emph{MIC} or an old \emph{MIC}. 
In the later case, a valid \emph{MIC} cannot be generated, because it is derived from \emph{PTK}, \emph{PTK} in turn is derived from the tuple <\emph{PMK},  \emph{ANonce}, \emph{SNonce}, MAC addresses of authenticator and supplicant>, \emph{PMK} in turn is derived from \emph{PSK}, and \emph{PSK} is derived from a Wi-Fi password. 
In other words, the adversary cannot replicate \emph{MIC} until and unless the Wi-Fi password is leaked.

Further, "WPA key data" field has encrypted RSNIE that contain the pairwise cipher suite selection, 
the encapsulated GTK and the GTK’s key identifier of authenticator. 
This encryption uses \emph{KEK} derived from \emph{PTK}. 
Hence, similar to \emph{MIC}, an adversary cannot forge this ciphertext unless and until the Wi-Fi password is compromised. 

Alternately, if a supplicant receives \emph{M3}, then it checks for the following: i)  if the replay counter is fresh, ii) if \emph{ANonce} in \emph{M3} is the same as that in \emph{M1}, iii) if decrypted RSNIE contains certain information identical to the one received in the beacon or probe response frame, iv) if \emph{MIC} is correct, and v) newly introduced A-OCI is valid. 
If any of these five checks fails, then the supplicant discards \emph{M3}. 
Note that the replay counter, \emph{ANonce}, and \emph{MIC} are not encrypted in \emph{M3}, whereas RSNIE is encrypted using \emph{KEK}. Thus, we argue that these checks will fail when \emph{M3} is either  replayed or crafted on fake or real channel.
In the former case, the checks on either the replay counter or \emph{ANonce} will fail, whereas, in the later case, the checks on either decrypted RSNIE or \emph{MIC} will fail because of \emph{KEK} or \emph{KCK} respectively.

\subsection{Implementation of Our Proposed Solution}
We have updated the existing C code base \cite{wpacode} for supplicant and authenticator to implement our proposed solution. Together the size of this code base is 71.5 MB and the complete code is kept in three main directories, namely \emph{src}, \emph{hostapd}, and \emph{wpa\_supplicant}. 
Identifying the exact C code files and the functions in those files that are relevant to our proposed scheme is a challenging task due to its complex control flow in the program execution. 
Even, it is challenging to get the code base correctly compiled and rebuilt without error in our local system due to various dependencies and version changes. 
We need to separately compile and build the supplicant and the authenticator codes, and there are several inter-dependencies in the whole code base. 
To identify the exact functions, we look for certain key phrases, like "sending of M1", "processing of M1", "sending of M2", "processing of M2", likewise for M3 and M4, in each of the files.\\


\begin{lstlisting}[caption= Code snippet of the updated WPA supplicant., label={lst:listing-cpp-supp}, frame=tb, language=C++]
int wpa_supplicant_send_2_of_4(struct wpa_sm *sm, const struct wpa_eapol_key *key const u8 *wpa_ie, const u8 *nonce, ...){
    ... 
    wpa_hexdump(MSG_DEBUG, "Replay Counter", reply->replay_counter, WPA_REPLAY_COUNTER_LEN);   
    u8 *wpa_ie_new=wpa_ie;// Pointer to new IE
    CFS=get_channel_freq_from_beacon();
    CNS=get_channel_no_from_beacon();
    u8 *wpa_ie_sign_S=wpa_supp_sign_2_of_4();
    wpa_ie_sign_S[20]=CFS; wpa_ie_sign_S[22]=CNS;
    os_memcpy(wpa_ie_new, wpa_ie_sign_S, 23);
    key_mic=(u8 *) (reply + 1);
    WPA_PUT_BE16(key_mic + mic_len, wpa_ie_len);
    // Copying updated Key Data
    os_memcpy(key_mic + mic_len + 2, wpa_ie_new, wpa_ie_len);
    os_free(rsn_ie_buf);
    os_memcpy(reply->key_nonce, nonce, WPA_NONCE_LEN);
    ...    
    return wpa_eapol_key_send();
}
\end{lstlisting}

It turns out that the function ``\emph{wpa\_supplicant\_process\_1\_of\_4()}'' and the function ``\emph{wpa\_supplicant\_send\_2\_of\_4()}'' within \emph{wpa.c} in \emph{rsn\_supp} subfolder of \emph{src} folder carry out the processing of \emph{M1} and sending \emph{M2} respectively at the supplicant.
Listing \ref{lst:listing-cpp-supp} shows the part of \emph{wpa\_supplicant\_send\_2\_of\_4()} that we have updated based on our proposed solution. 
Among others, this function takes as arguments a pointer to a structure \textit{struct wpa\_sm}, a pointer to another structure \emph{struct wpa\_eapol\_key}, two pointers to \textit{const} structure \emph{u8}. 
These structures contain certain parameters to compute different security parameters.
For example, the pointer  \emph{wpa\_ie} of \emph{u8} structure contains parameters to compute RSNIE, \emph{nonce} pointer contains parameters to compute \emph{SNonce}, and \emph{key} pointer contains parameters to compute \emph{MIC}. 
Further, \emph{wpa\_ie} points to an array of \textit{utf8} encoded characters and this is the array that contains RSNIE information. 
This array can grow up to 256 bytes (according to Section $\oint$ 7.3.2.25 in \cite{ieeestandardammendemnt6}). Currently, this array contains 22 bytes of information as specified in the \emph{WPA Key Data Length} field.

The new code is shown from Line 4-13 in Listing \ref{lst:listing-cpp-supp}.
We utilize the pointer to \emph{wpa\_ie\_sign\_S} array to include additional 23 bytes, where first 20 bytes contain the signature, \emph{$Sign_S$}, the next 2 bytes contain the channel frequency, \emph{$CF_S$}, in variable $CFS$, and the last 1 byte contains the channel number, \emph{$CN_S$}, in variable $CNS$. 
The signature is computed using \emph{wpa\_supp\_sign\_2\_of\_4()} function that uses \emph{HMAC-SHA1()} function (as described in Section \ref{sec:pro_scheme}). First, a new pointer \emph{wpa\_ie\_new} is initialized with \emph{wpa\_ie} in line 4. 
Then \emph{$CFS$}, and \emph{$CNS$} are computed followed by obtaining \emph{$Sign_S$} in lines 5-8. 
These three parameters are then inserted into \emph{ wpa\_ie\_new} array by using \emph{os\_memcpy()} function in line 9 and 13. 
Thus, a total of 9 lines are newly added into the \emph{wpa\_supplicant\_send\_2\_of\_4()} function, including the invocations of other functions.
This function finally invokes \emph{wpa\_eapol\_key\_send()} function within the return statement of \emph{wpa\_supplicant\_send\_2\_of\_4()} function.

\begin{lstlisting}[caption= Code snippet of the updated WPA authenticator., label={lst:listing-cpp-auth}, frame=tb, language=C++]
int ft_check_msg_2_of_4(struct wpa_eapol_ie_parse *kde ...){
    const u8 *rsn_data = kde.rsn_ie;
    size_t rsn_data_len=kde.rsn_ie_len;
    CFA=get_channel_freq_from_config();
    CNA=get_channel_no_from_config();
    u8 *wpa_ie_sign_A=ft_compute_sign_2_of_4();
    wpa_ie_sign_A[20]=CFA; wpa_ie_sign_A[22]=CNA;
    if(os_memcmp(rsn_data + rsn_data_len - 23, wpa_ie_sign_A, 23)==0){wpa_send_eapol();}
    else{ wpa_sta_disconnect(wpa_auth, sm->addr, WLAN_REASON_PREV_AUTH_NOT_VALID);}
    wpa_printf(MSG_DEBUG, "WPA: Received EAPOL-Key from ");
     ...}
\end{lstlisting}

Similar to the supplicant code, we have updated \emph{ft\_check\_msg\_2\_of\_4()} function in \emph{wpa\_auth.c} file in the \emph{ap} subfolder in the \emph{src} folder to update the authenticator code. 
This function accepts as argument a pointer, i.e., \textit{kde}, to the structure \emph{wpa\_eapol\_ie\_parse} and the structure contains the additional 23 bytes of RSNIE that is present in the received \emph{M2} as a result of modified supplicant code. 
Listing \ref{lst:listing-cpp-auth} shows the portion of this function having our new code. 
In line 2, RSNIE data is stored in a pointer, i.e., \textit{rsn\_data}, and its length is stored in another variable, i.e., \textit{rsn\_data\_len}, in Line 3.
The next two lines, i.e., lines 4 and 5, collects the channel frequency and channel number in the variable in $CFA$ and $CNA$ respectively from the configuration file of \emph{hostapd}. 
In line 6, we compute the signature $Sign_A$ using our newly added function, named \emph{ft\_compute\_sign\_2\_of\_4()}, and stored in an array whose pointer is returned. 
Line 7 places $CFA$ and $CNA$ in the array pointed by \emph{wpa\_ie\_sign\_A} pointer, making the array of size 20 + 2 + 1 = 23 bytes. 
In line 8, the \emph{if()} statement compares the A-OCI at the authenticator using \emph{os\_memcmp()} function; if succeeds then \emph{M3} is sent using \emph{wpa\_send\_eapol()} function, otherwise \emph{deauth} frames is sent using \emph{wpa\_sta\_disconnect()} function in line 9. 
Note that the comparison starts from $23^{rd}$ byte, as first 22 bytes contain the existing RSNIE values, and both \emph{wpa\_send\_eapol()} and \emph{wpa\_sta\_disconnect()} are existing functions. 
Thus, a total of 8 lines is added newly in \emph{wpa\_auth.c} file.

\section{Experiments and Results}
\label{sec:exp_Setup}

\subsection{The Setup}
We use a desktop with Ubuntu 20.04 OS for the majority of the compilation and execution of the updated C codes for the supplicant and authenticator. 
The updated authenticator, i.e., \textit{hostapd}, is executed in a Raspberry Pi model 3 B+ to create a realistic Wi-Fi router. 
The required dependencies are installed before compiling the supplicant and the \textit{hostapd}. 
To compile the code 
of supplicant, we use the command \texttt{make BINDIR=/usr/sbin LIBDIR=/usr/lib} within the \emph{wpa\_suppli-cant} folder. 
Similarly, we execute the same command within the \textit{hostapd} to compile its code. 
Essentially, both these folders contain their individual \emph{Makefile}s; 
\emph{src} folder contains the common files used in both the supplicant and the authenticator.

To execute \textit{hostapd}, we  use Alfa Wi-Fi adapter (Model: AWUS036-NHA) in master mode along with a configuration file that contains key-value pairs used in \textit{hostapd} for drivers, channels, BSSID, interfaces, PSK, and key management.
Finally, the command takes the form: \texttt{./hostapd -i iface\_name -c /etc/hostapd/hostapd.conf -d}. 
Similarly, to execute the binary of supplicant, we use a D-link (model: DWA-131) Wi-Fi adapter in managed mode along with its configuration file having key-value pairs for  parameters like \emph{SSID}, \emph{key management}, and pre-shared key (PSK). 
The command becomes: \texttt{wpa\_supplicant -i iface\_name  -c /etc/wpa\_supplicant/configuration\_file -d
}, where ``-d'' indicates the execution be in debug mode, to execute the updated supplicant code. 
Our solution requires an update in the firmware and we believe that a patch can be issued to already deployed WPA2 enabled devices. 
Our solution can be easily deployed in WPA2 compatible devices like Wi-Fi routers, as the binary obtained after compiling the code base is of 6.4 MB and 5.3 MB sizes for the supplicant and \textit{hostapd} respectively. The total difference in size of binaries compared to base code is 18.7 KB.

\subsection{Results of Empirical Verification}
\label{sec:analysis}
\begin{figure}[!t]
\centerline{\includegraphics[width=0.9\linewidth]{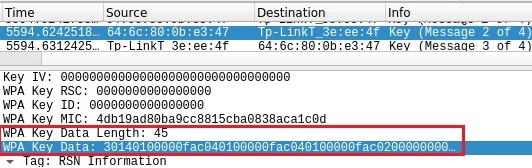}}
\caption{Sign. appended with RSNIE in M2.}
\label{fig:sigmsg2}
\end{figure}

To validate the updated codes of supplicant and authenticator, we have captured Wi-Fi traffic and inspected the payloads in 4WH frames. 
Figure~\ref{fig:sigmsg2} depicts a snap of the Wi-Fi trace captured in monitor mode. 
The highlighted portion indicates the presence of the additional 23 bytes (22+23=45) of A-OCI in \emph{M2}. 
The next packet \emph{M3} in figure~\ref{fig:sigmsg2}, but not expanded, in the same channel indicates that the authenticator could validate the signature received in \emph{M2}. 

\section{Formal Verification of A-OCI}
\label{sec:formal_ana}

In this section, we present the  details of automatic formal verification of our proposed solution using Tamarin Prover \cite{cremers2013tamarin}, and compare the results of the state-of-the-art formal analysis of WPA2 \cite{casusenix2020}. 
Further, we use a state-of-the-art Wi-Fi fuzzed, called Greyhound \cite{greyhoundTDSC2020}, to check if updated WPA2 supplicant is still vulnerable to KRACK.

\subsection{WPA2 and KRACK in Tamarin Prover}
The existing work in \cite{casusenix2020} have used a total of 69 rules to model the basic operation of WPA2 protocol in general, 4WH in particular, and 67 lemmas to formally verify the security properties against KRACK on 4WH. 
Among others, we consider that the \emph{Rule 1}, termed as \emph{Supp\_Rcv\_M3\_repeat}, deemed as the most relevant for the purpose of this work. 

\begin{tcolorbox}[colback=cyan!5!white,colframe=cyan!75!black, title=Rule 1]
\begin{flushleft}
\scriptsize{rule Supp\_Rcv\_M3\_repeat:\\
\hspace{0.2cm}  {let}\\
\hspace{0.5cm}        oldPTK = KDF(<PMK1, ANonce1, SNonce1>)\\
\hspace{0.5cm}        newPTK = KDF(<~PMK, ANonce, ~SNonce>)\\
\hspace{0.5cm}        ctr = S(ctr\_minus\_1)\\
\hspace{0.5cm}        ctr\_m3 = S(ctr\_m3\_minus\_1)\\
\hspace{0.5cm}       oldGTKNonce = <N(m), authID2>\\
\hspace{0.5cm}       oldGTKData = <oldGTK, oldGTKNonce, \$oldIndex>\\
\hspace{0.5cm}        m3 = <ctr\_m3, senc(newGTKData, newPTK)>\\
\hspace{0.2cm}  {in}\\
\hspace{0.5cm}{[SuppState(\textasciitilde suppThreadID,'PTK\_INIT\_DONE',
<\textasciitilde suppID, \textasciitilde PMK, \textasciitilde authThreadID, oldPTK, oldGTKData, ANonce, \textasciitilde SNonce, ctr>),} 
{In\_Supp(<m3, mic\_m3>,\textasciitilde suppThreadID, oldPTK)]}
\hspace{0.5cm}{---[SuppReceivesM3Ag(\textasciitilde suppThreadID,\textasciitilde suppID, \textasciitilde PMK, \textasciitilde authThreadID, oldPTK, newGTK, ANonce, \textasciitilde SNonce, ctr\_m3), 
SuppSeesCtr(\textasciitilde suppThreadID, \textasciitilde PMK, ctr\_m3), 
Eq(mic\_m3, MIC(newPTK, m3)) ]}$ \!\!\rightarrow $ \\
\hspace{0.5cm}{[SuppState(\textasciitilde suppID, \textasciitilde PMK, oldPTK, \textasciitilde suppThreadID, 'PTK\_CALC\_NEGOTIATING', 
                <\textasciitilde suppID, \textasciitilde PMK, \textasciitilde authThreadID, oldPTK, oldGTKData, newGTKData, 
                 ANonce, \textasciitilde SNonce, ctr\_m3>)}]}\\

\end{flushleft}
\end{tcolorbox}
 
The "fact on left" in \emph{Rule 1} shows two facts, namely \texttt{SuppState()} and \texttt{In\_Supp()}. 
\texttt{SuppState()} fact indicates that the supplicant is in \emph{PTK\_INIT\_DONE} state and it has a fresh value of PMK, i.e., $~PMK$, an old value of PTK, i.e., $oldPTK$, an old value of group key data,  i.e., $oldGTKData$, an old value of ANonce, i.e., $ANonce$, a fresh value of SNonce, i.e., $~SNonce$, and an old value of counter, i.e., $ctr$. 
\texttt{In\_Supp()} indicates that the supplicant receives \emph{M3} from the network with an $oldPTK$. This rule basically states three action facts, i.e., \emph{SuppReceivesM3Ag()}, \emph{SuppSeesCtr()}, and \emph{Eq()}, that leads to  verification of KRACK.

Among others, \emph{SuppReceivesM3Ag()} considers as inputs a fresh value of $PMK$, an old value of $PTK$ and an old value of $ctr\_m3$, and checks if the timestamp, replay counter, and MIC are fresh in the received \emph{M3}. 
Similarly, \emph{SuppSeesCtr()} checks if the replay counter, i.e., $ctr\_m3$, is repeated. 
\emph{Eq()} checks the validity of MIC in the received \emph{M3}. 
The "fact on right" is \emph{SuppState()}, and it specifies that the supplicant transits to \emph{PTK\_CALC\_NEGOTIATING} state with a value tuple containing the values of  $oldPTK$, $oldGTKData$, $ANonce$ and $~SNonce$. 
This fact basically correlates another rule that is used to define the specified state.

\begin{tcolorbox}[colback=cyan!5!white,colframe=cyan!75!black, title=Restriction 1]
\begin{flushleft}
\scriptsize{restriction ReplayCounterM3Again:\\
\hspace{0.3cm}    "All suppThreadID suppID PMK authThreadID PTK GTK ANonce SNonce ctr\_m3 \#t2.\\
\hspace{0.5cm}     SuppReceivesM3Ag(suppThreadID, suppID, PMK, authThreadID, PTK, GTK, ANonce, SNonce, ctr\_m3) @ t1\\
\hspace{0.5cm}     ==> not Ex \#t1. t1 < t2 \& \\
                    SuppSeesCtr(suppThreadID, PMK, ctr\_m3) @ t1"}\\
\end{flushleft}
\end{tcolorbox}

The formal framework in \cite{casusenix2020} has used certain \emph{restriction}s (a restriction is similar to a lemma in Tamarin Prover) to put in certain constrains. 
Among others, the \emph{Restriction 1} specifies that if an \emph{M3} is received with \texttt{ctr\_m3} at a time \texttt{t2}, then there cannot exist a same \texttt{ctr\_m3} in a previous \emph{M3} at another time \texttt{t1}, i.e., \texttt{t1} less than \texttt{t2}. 
In other words, even if \emph{M3} is received multiple times, the replay counters in any of \emph{M3}s cannot be repeated.

\subsection{Evaluation using Formal Analysis }
We have newly introduced a \emph{Rule 2}, termed as \emph{Supp\_Rcv\_M1\_Snd\_M2}, into the existing formal verification framework of WPA2 proposed in \cite{casusenix2020}.
In the existing version of this rule, a supplicant being in \emph{`INIT\_R1\_SA'} state indicated by \emph{SuppState()} fact receives \emph{M1} indicated by \emph{In\_Supp()} fact, obtains a fresh value of \emph{SNonce} and messageID. 
\emph{SuppReceivesM1()} and \emph{SuppSeesCtr()} action facts indicate that the supplicant receives \emph{M1} and 
finds a fresh value of PMK and a value of counter.
In particular, \emph{SuppReceiveM1()} checks for the timestamp and repetition of \emph{M1}. 
\emph{SuppSeesCtr()} checks for the replay counter in \emph{M1}. 
The "fact on right" indicates that the supplicant transits to \emph{`PTK\_START'} state and sends \emph{M2} using user-defined \emph{SuppState()} and \emph{OutSuppSndM2()} facts respectively. 
In addition, \emph{OutSuppSndM2()} fact calculates MIC using another user-defined fact, i.e., \emph{MIC()}, which is passed to \emph{M2}.

To incorporate our proposed solution, 
we have inserted a set of three new parameters within the \emph{OutSuppSnd()} fact in "fact on the right" within the existing \emph{Supp\_Rcv\_M1\_Snd\_M2} rule, shown in pink in the \emph{Rule 2}. 
The first new parameter is computed using \emph{hash()} fact, the last two new parameters are channel frequency ($CF$) and channel number ($CN$).  
Essentially, the \emph{hash()} takes as inputs the \emph{newPTK}, \emph{ANonce}, \emph{SNonce}, \emph{CF}, and \emph{CN} to compute $Sign_S$.

\begin{tcolorbox}[colback=cyan!5!white,colframe=cyan!75!black, title=Rule 2]
\begin{flushleft}
\scriptsize{rule Supp\_Rcv\_M1\_Snd\_M2:\\
\hspace{0.2cm}{let} \\
\hspace{0.5cm}oldPTK = KDF(<PMK1, ANonce1, SNonce1>)\\
\hspace{0.5cm}newPTK = KDF(<\textasciitilde PMK, ANonce, \textasciitilde SNonce>)\\
\hspace{0.2cm}{in} \\
\hspace{0.3cm}{[SuppState(\textasciitilde suppThreadID, 'INIT\_R1\_SA', 
<\textasciitilde suppID, \textasciitilde PMK ...>, channel),} 
{In\_Supp(m1, \textasciitilde suppThreadID, oldPTK),} 
{Fr(\textasciitilde SNonce),}
{Fr(\textasciitilde messageID)]} \\
\hspace{0.5cm}{---[SuppReceivesM1(\textasciitilde suppThreadID,\textasciitilde suppID...,} \\
\hspace{0.8cm}{SuppSeesCtr(\textasciitilde suppThreadID, \textasciitilde PMK, ctr)...]} $ \!\!\rightarrow $ \\
\hspace{0.3cm}{[SuppState(\textasciitilde suppThreadID, 'PTK\_START',}
{<\textasciitilde suppID, \textasciitilde PMK...)>,} 
{OutSuppSndM2(<m2, SNonce, MIC(newPTK, m2)>, \textcolor{purple}{hash(newPTK, ANonce, SNonce, CF, CN), CF, CN)}]}}
\end{flushleft}
\end{tcolorbox}

\begin{tcolorbox}[colback=cyan!5!white,colframe=cyan!75!black, title=Rule 3]
\begin{flushleft}
\scriptsize{rule Auth\_Rcv\_M2:\\
\hspace{0.3cm}    {let} \\
\hspace{0.5cm}        ctr = S(ctr\_minus\_1)\\
 \hspace{0.5cm}       \textcolor{purple}{m2 = <ctr, SNonce>}\\
\hspace{0.5cm}        PTK = KDF(<PMK1, ANonce1, SNonce1>)\\
\hspace{0.5cm} \textcolor{purple}{$Sign_A$ = hash(PTK, SNonce, ANonce, CF, CN)}\\
\hspace{0.3cm}{in} \\
\hspace{0.5cm}{[ AuthState(\textasciitilde authThreadID, 'PTK\_START', <\textasciitilde authID, \textasciitilde PMK, \textasciitilde suppThreadID, PTK, \textasciitilde ANonce, oldSNonce, ctr>), \\
\hspace{0.3cm} In\_Auth(<m2, mic\_m2>, \textasciitilde authThreadID, PTK, \textcolor{purple}{$Sign_A$, CF, CN)} ]}\\
    {--[ AuthReceivesM2(\textasciitilde authThreadID, \textasciitilde authID, \textasciitilde PMK, \textasciitilde suppThreadID, PTK, \textasciitilde ANonce, SNonce, ctr, \textcolor{purple}{$Sign_S$, CF, CN})] $\rightarrow $ } \\ 
    {[ AuthState(\textasciitilde authThreadID, 'PTK\_CALC\_NEGOTIATING', 
                <\textasciitilde authID, \textasciitilde PMK, \textasciitilde suppThreadID, PTK, \textasciitilde ANonce, SNonce, ctr, <m2, mic\_m2>, \textcolor{purple}{$Sign_A$, CF, CN}>) ]}}
\end{flushleft}
\end{tcolorbox}

\noindent Similarly, we have updated the existing \emph{Auth\_Rcv\_M2} rule in authenticator to receive and verify the signature, \emph{CF} and \emph{CN}, shown in \emph{Rule 3}. 
The rule newly considers $m2$ as a tuple containing $ctr$, $SNonce$, $CF$ and $CN$, and computes $Sign_A$ using \emph{hash()} fact by taking the parameters $PTK$, $SNonce$, $ANonce$, $CF$ and $CN$; highlighted in pink. 
In "fact on left", the \emph{AuthState()} fact indicates that the supplicant is in "PTK\_START" state, \emph{In\_Auth()} fact indicates the reception of \emph{M2} containing $Sign_S$, $CF$, $CN$. 
In "action fact", the \emph{AuthReceivesM2()} is updated to check the validity of $Sign_S$ received in \emph{M2}. 
In "fact on right", the \emph{AuthState()} fact indicates that the authenticator transits to "PTK\_CALC\_NEGOTIATING" state.
We have updated this fact to include $Sign_A$ as a new parameter, i.e., $Sign_A$ is passed as a new parameter to the next state. 
Hence, Auth\_Check\_MIC\_M2\_Snd\_M3 rule sends \emph{M3} to the supplicant after checking the MIC and signature using \emph{Eq(mic\_m2, MIC(newPTK, m2)}, and \emph{Eq($Sign_A$, $Sign_S$)} functions. 
If MIC and signature are valid, then the protocol continues, otherwise fails. 
Thus, we have augmented the existing formal verification framework to automatically verify our proposed solution.

\begin{table*}[!t]
\centering
\caption{Result metrics of executing the updated framework.  }
\label{tab:res}
\resizebox{0.7\textwidth}{!}{
\begin{tblr}{
  row{1} = {c},
  row{7} = {c},
  row{8} = {c},
  row{9} = {c},
  row{10} = {c},
  row{11} = {c},
  cell{2}{1} = {r=2}{c},
  cell{2}{2} = {r=2}{c},
  cell{2}{3} = {c},
  cell{2}{4} = {c},
  cell{2}{5} = {c},
  cell{3}{3} = {c},
  cell{3}{4} = {c},
  cell{3}{5} = {c},
  cell{4}{1} = {r=2}{c},
  cell{4}{2} = {r=2}{c},
  cell{4}{3} = {c},
  cell{4}{4} = {c},
  cell{4}{5} = {c},
  cell{5}{3} = {c},
  cell{5}{4} = {c},
  cell{5}{5} = {c},
  cell{6}{1} = {c},
  cell{6}{2} = {c},
  cell{6}{3} = {c},
  cell{6}{4} = {c},
  cell{7}{1} = {r=2}{},
  cell{7}{2} = {r=2}{},
  cell{9}{1} = {r=2}{},
  cell{9}{2} = {r=2}{},
  cell{12}{2} = {c},
  cell{12}{3} = {c},
  cell{12}{4} = {c},
  cell{12}{5} = {c},
  cell{12}{6} = {c},
  cell{13}{2} = {c},
  cell{13}{3} = {c},
  cell{13}{4} = {c},
  cell{13}{5} = {c},
  cell{13}{6} = {c},
  vline{-} = {1,6,11-13}{},
  vline{1,7} = {1,2,3,4,5,6,7,8,9, 10}{},
  vline{7} = {3,5,8,10}{},
  hline{1-2,4,6-7,9,11-12,14} = {-}{},
  hline{3,5,8,10} = {3}{},
}
  Property       & Object                            & Entity                 & Total Rules (69)        & {Total \\~Lemmas (67)}   & Time (sec)         \\
$\mathcal{A}$  (\cite{casusenix2020}) & { 4WH\\ }             & Supplicant             & 1                   & ~1                  &           ~~~3 sec         \\
               &                                   & Authenticator          & 1                   & ~1                  &    ~~~3 sec                \\
$\mathcal{S}$  (\cite{casusenix2020})      & PTK, PMK, GTK                     & Supplicant             & 27                  & 6                   &           ~~~3.3 sec         \\
               &                                   & Authenticator          & 39                   & 10                  &   ~~~3.5  sec               \\
 Property     & Object                            & Entity                 & {Updated Rules\\~}  & {Updated Lemmas\\~} & ~Time (sec)        \\
$\mathcal{A}$ (Our work) & {4WH \\}               & Supplicant             & 7                   & 1                   & 3 sec              \\
               &                                   & Authenticator          & 2                   & 7                   & 4.2 sec            \\
$\mathcal{I}$ (our work)     & {PTK, Channel, \\SNonce, ANonce } & Supplicant             & 7                   & 1                   & 2 sec              \\
               &                                   & Authenticator          & 2                   & 7                   & 4.2 sec            \\
Comparison     & { $\mathcal{I}$ of \\channel}          & {$\mathcal{I}$ of \\Nonce} & $\mathcal{A}$ of 4WH & {$\mathcal{S}$ of \\PTK}  & {$\mathcal{S}$ of \\PMK} \\\cite{casusenix2020}   & {\xmark\\~}                           & \xmark                     & \xmark                   & \cmark                  &\cmark                \\
Our Work       & \cmark                                & \cmark                     & \cmark                  & \cmark                  & \cmark                 
\end{tblr}}\\[4pt]
\footnotesize{$\mathcal{A}$: Authentication, $\mathcal{S}$: Secrecy , $\mathcal{I}$: Integrity, 4WH: 4-Way Handshake}
\end{table*}

\begin{figure}[htbp]
\centerline{\includegraphics[width=\linewidth, height=2.4in]{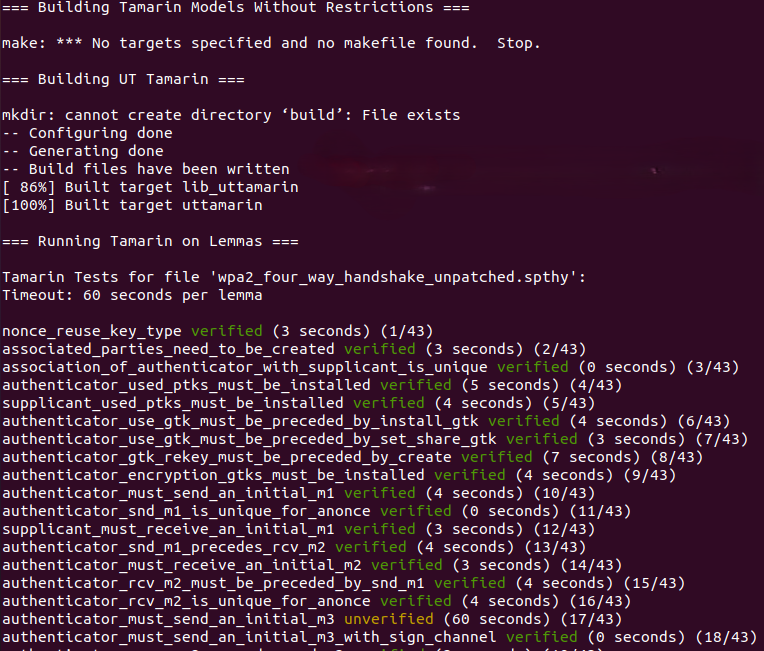}}
\caption{Execution of the lemma in Tamarin Prover}
\label{fig:tamexe}
\end{figure}

Finally, we run the automatic proofs of the updated formal verification framework of WPA2. Figure \ref{fig:tamexe} shows the execution of the lemmas in the terminal. 
Table \ref{tab:res} shows the results of the formal verification of A-OCI in WPA2. 
Basically, the existing work in \cite{casusenix2020} ensures the secrecy of PTK, PMK, and GTK. 
However, there are no rules or corresponding lemmas to detect the channel-based MiTM or verify the integrity of \emph{M1}, \emph{M2}, \emph{M3} and \emph{M4}. We have updated a total of 9 rules and 8 lemmas in the existing framework of the WPA2 in \cite{casusenix2020} to formally verify our proposed solution in WPA2 in general, and 4WH in particular. 
To ensure the integrity of the handshake messages, we have introduced A-OCI in the form of signature and channel information in the \emph{Supp\_Rcv\_M1\_Snd\_M2} and related rules. 
The patched version of the WPA2 model with additional security lemmas proposed in \cite{casusenix2020} can prove the security properties of our proposed modification in WPA2. We stop the re-installation of PTK and terminate the handshake session by sending an authenticated \emph{deauth} frame if a Ch-MitM is detected.

\subsection{Evaluation using Greyhound Fuzzer}
To automatically test the vulnerabilities related to KRACK, we consider a recently proposed Wi-Fi fuzzer, called \textit{Greyhound} \cite{greyhoundTDSC2020}, that has the capability to test a total of 11 CVEs including 3 relevant to KRACK and related attacks (these CVEs are \textit{CVE-2017-13077, CVE-2017-13078, CVE-2017-13080}).  
Greyhound has the ability to fuzz and inject any of \emph{M1}, \emph{M2}, \emph{M3} and \emph{M4} in 4WH. 
Basically, this fuzzer can discover any of 8 existing and 3 new vulnerabilities in Wi-Fi supplicant. 
Nonetheless, the CVE \textit{CVE-2017-13077} can be exploited to re-install PTK in a supplicant leading to KRACK. 
In brief, Greyhound has been applied on 5 different supplicants, namely OnePlus 5T, Raspberry Pi 3, ESP8266, ESP32, and a medical device (wireless smart syringe pump), and it has reported that Raspberry Pi 3 suffers  \textit{CVE-2017-13077}. 
Interestingly, while Android 6.0.1 has been found to be vulnerable as reported in \cite{vanhoefCCS2017}, Android 8.1 is not vulnerable to \textit{CVE-2017-13077} as reported in \cite{greyhoundTDSC2020} due to a security patch from October, 2018.

Our analysis of Greyhound implementation reveals that it can transmit fuzzed \emph{M3} repeatedly to a supplicant without altering the channel information or forcing to switch the real operating channel. 
Thus, we consider that the fuzzer can check how a supplicant can respond to a fuzzed \emph{M3}, that may lead to the detection of \textit{CVE-2017-13077}. 
Nevertheless, we have considered Greyhound to check whether it can report the same vulnerability on our proposed A-OCI enabled WPA2 supplicant on Ubuntu 20.04 running \textit{version v2.9}. 

Table \ref{tab:fuz} shows a summary of the reports generated by Greyhound in our testbed for different WPA2 supplicant. 
It turns out that our A-OCI enabled supplicant does not suffer the vulnerability, whereas the existing supplicant in Raspberry Pi3 and Linux does. 
Basically, the A-OCI enabled supplicant does not accept the fuzzed \emph{M3}, and hence Greyhound reports it as not vulnerable. 

\begin{table}[!t]
\centering
\caption{Result Metrics of Fuzzed WPA2 Supplicant}
\label{tab:fuz}
\footnotesize\setlength{\tabcolsep}{2pt}
\begin{tabular}{|p{1.15in}|c|c|c|} 
\hline
\textbf{WPA2 Supplicant}            & \textbf{KRACK} & \textbf{Fuzzed M1}    & \textbf{Fuzzed M3}     \\ 
\hline
Linux (wpa\_supplicant v2.6)      & \cmark     & Accepted     & Accepted      \\ 
\hline
macOS (v15.7.3)                   &  \xmark     & Not-Accepted & Not-Accepted  \\ 
\hline
SmartPhone (Vivo T3, Android v15) &  \xmark    & Accepted     & Not-Accepted  \\ 
\hline
Raspberry Pi 3~                   &   \cmark    & Accepted~    & Accepted      \\ 
\hline
A-OCI enabled supplicant          &   \xmark    & Accepted~    & Not-Accepted  \\
\hline
\end{tabular}
\end{table}

\section{Discussion of Our Proposed Solution}
\label{sec:discus}

In this section, we discuss the potential of our proposed solution to counter the limitations in the newly proposed WPA3 protocol suite. \\

\noindent{\textbf{Dragonfly Handshake.}
\label{sec:dragon}
Figure \ref{fig:dfh} shows the Simultaneous Authentication of Equals (SAE) algorithm in dragonfly handshake \cite{dfh} supposed to authenticate the supplicant and authenticator. 
Unlike 4-way handshake in WPA2, SAE in WPA3 ensures a different PMK for every host even if the Wi-Fi password is same. 
Basically, the derivation of PMK in SAE  involves three broad steps: i) Derivation of the Password Element (PE), ii) Authentication commit message (Auth-commit), and confirm message (Auth-confirm) and iii) Setting the PMK.

\begin{figure}[htbp]
\centerline{\includegraphics[width=0.8\linewidth]{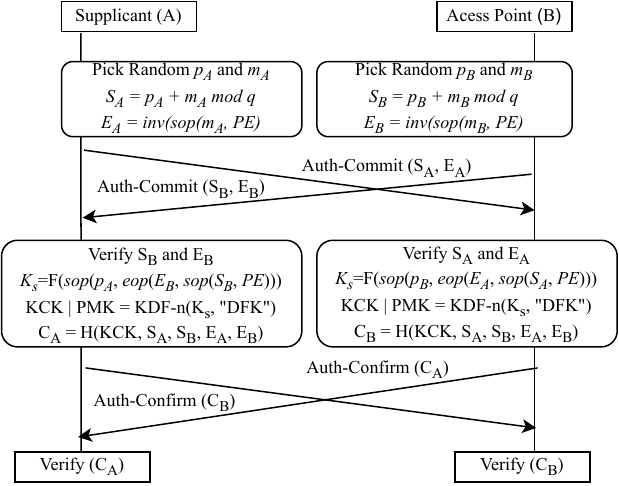}}
\caption{Dragon Fly Handshake.}
\label{fig:dfh}
\end{figure}

\textit{Derivation of PE:} SAE supports Elliptic Curve Cryptography (ECC) with elliptic curves over a prime field (ECP groups), and Finite
Field Cryptography (FFC) with multiplicative groups modulo a prime $q$ (MODP groups). 
The handshake starts by the supplicant and the authenticator, each deriving a secret element, called the Password Element (PE) which is a $[x,y]$ point on the elliptic curve (EC). 
The derivation needs a seed that is generated using a function that takes as argument the Wi-Fi password, MAC  Addresses of the supplicant and authenticator. 
This seed is then used in a \emph{hunting and pecking} procedure to generate the PE, where the procedure uses a loop with at least $k$ (=40) iterations. 

\textit{Auth-Commit and Auth-Confirm messages:} 
In this step, both the supplicant and the authenticator generate two random numbers.
The supplicant, i.e., $A$, computes a scalar $S_A$ as $S_A = p_A + m_A mod ~q$, where $p_A$ and $m_A$ are the two random numbers called as \emph{private} and \emph{mask} respectively, and computes an element $E_A$ as $E_A = inv(sop(m_A, PE))$, where $sop(x,y)= Y^x mod~p$ is called as scalar operation function and $inv()$ is an inverse function. 
Similarly, the authenticator, i.e., $B$, computes $S_B$ and $E_B$ as its scalar and element.
Both of them then exchange their scalar and element, followed by their verification.
%
If the verification fails, then SAE must be terminated and authentication fails.

Using PE, scalar and element, the supplicant (vis-a-vis the authenticator) derives a shared secret $K_s$ as  $K_s = F(sop(p_A, eop(E_B, sop(S_B,PE))))$, where $eop(X, Y) = X*Y mod~p$ is called as element operation function. 
To enforce key separation and cryptographic hygiene, the shared secret is stretched into two subkeys using the key define function $KDF\text-n(K_s, ``DragonFly Key Derivation (DFH)")$, where $n=512$ in SAE: i)  key confirmation key (KCK) -- used in the authentication confirm messages and ii)  pairwise master key (PMK) -- used to derive PTK for 4-way handshake. 
Note that KCK here is not the same as that in 4-way handshake in WPA2. 
Next, a confirmation data element $C_A$ is computed at the supplicant (vis-a-vis the authenticator) using a random function \emph{H()} that takes as input KCK, $s_A$, $s_B$, $E_A$, and $E_B$, and transmitted to the authenticator (vis-a-vis the supplicant) using \emph{Auth-Confirm} messages. 
If the verification of $C_B$ (or $C_A$) at the supplicant fails, then SAE fails; otherwise, it succeeds. 

\textit{Setting of PMK:}
PMK generated as $PMK = KDF\text-512(keyseed,  ``SAE~KCK\\~and~ PMK",  (s_A + s_B) ~modulo ~r)$, where $keyseed = H(<0>32, K_s)$, during the execution of SAE and used only after the verification of \emph{Auth-Confirm} messages. 
Generating the PTK from the PMK, and 4-way handshake is same as that in WPA2.

\noindent{\textbf{Protection of Management Frame (PMF).}}
IEEE 802.11w \cite{pmfstandard} is an amendment to IEEE Std 802.11 that includes PMF. 
Unlike WPA2, WPA3 mandates the use of PMF.
The authenticator has to set the Management Frame Protection Capable (MFPC) and Management Frame Protection Required (MFPR) fields in the RSNIE to 1 so that the supplicants are forced to use the functionalities of PMF.
Basically, PMF prevents unsolicited deauth, disassoc, and channel switch announcement frames in WPA3. 


\noindent{\textbf{Operating Channel  Validation.}}
The work in \cite{OCVWisec2018} has proposed to use OCI in every Wi-Fi frame that negotiates session key. In this case, the OCI contains 3 bytes to define its type, length, and value, and 3 bytes to indicate channel number and channel frequency; totaling 6 bytes of OCI. 
Note that the OCI in this proposal does not require any security protection, like authentication or integrity.
However, the newly proposed WPA3 \cite{wpa3ocv} specifies the provision of authentication and integrity protection for any frame that includes OCI, e.g., using PMF. 

\noindent{\textbf{Efficacy of Our Proposed Solution.}}
Our proposed solution may be considered as a combination of the proposal in \cite{OCVWisec2018} and the specification in \cite{wpa3ocv}, where we have included 23 bytes of A-OCI as part of the RSNIE in \emph{M2} for the first time in the supplicant.
A-OCI is then verified at the authenticator and, on success, it transmits \emph{M3}.

In fact, the work in \cite{wpa3dragonfly} indicates that WPA3 can suffer from certain attacks, like downgrade and dictionary attacks, due to the provision of \emph{transition mode}. 
The \emph{transition mode} basically ensures backward compatibility with the existing WPA2. 
However, as soon as the existing WPA2 is operating the attacks, like KRACK, are possible. 
Thus, we claim that our proposed solution can be practically viable that is inline with the proposal in \cite{OCVWisec2018} and the specification in \cite{wpa3ocv}, and has the potential to counter the attacks described in \cite{wpa3dragonfly} as it does not require to deploy WPA3. \\



\section{Related Work}
\label{sec:rel_wrk}
Despite its widespread adoption, analyzing the WPA2 protocol suite and discovering its vulnerability is not new. An early work on 802.11( i.e., security standard in Wi-Fi) by Changhua He et al. in ~\cite{changhua4wayhandshakeDOS2004} has demonstrated that 4-way handshake is vulnerable to DoS attack when forged \emph{m1} is sent repeatedly to generate different and inconsistent PTK keys. 
Table \ref{tab:relpre} shows a summary of the most relevant existing works that specifically discover attacks on WPA2 and propose certain solution to those attacks.
The work in \cite{mathyusenix2018woot} has applied symbolic execution of supplicant code in WPA2 and discovered that certain attacks, like DoS, timing side channel, and memory corruption, are possible due to the vulnerability in "key data" field length that causes the buffer overflow. The work in \cite{OCVWisec2018} has proposed to use 6 bytes of OCI in every frame in 4-way handshake so that the attacks like KRACK can be prevented. 
Consequently, the work in \cite{mathywisec2020probeacon} has proposed to use OCI in other management frames, like beacons and channel switch announcements, so that attacks like channel-based MitM can be prevented.

\begin{table}[!t]
\centering
\caption{Comparison of existing works with our work.}
\label{tab:relpre}
\resizebox{0.5\textwidth}{!}{
\begin{tblr}{
  column{2} = {c},
  column{3} = {c},
  cell{1}{1} = {r=2}{},
  cell{1}{2} = {c=2}{},
  cell{1}{5} = {c=2}{c},
  cell{1}{7} = {c=2}{c},
  cell{2}{4} = {c},
  cell{3}{1} = {c},
  cell{3}{4} = {c},
  cell{4}{1} = {c},
  cell{4}{4} = {c},
  cell{5}{1} = {c},
  cell{5}{4} = {c},
  cell{6}{1} = {c},
  cell{6}{4} = {c},
  cell{7}{1} = {c},
  cell{7}{4} = {c},
  cell{8}{1} = {c},
  cell{8}{4} = {c},
  hline{1,3,8-9} = {-}{},
  hline{3} = {2-8}{},
}
\diagbox{{[}Rel. Work]}{{[}Metrics]} & Code &   ~~~Attacks &       ~~~~~~~~~Attacks         & {Security} &     & Analsysis &    \\
                       & MS   & MA & MLA             & OCI                   & PMF & PA        & FA \\
\cite{casusenix2020, springerSTM2020rajiv}                             & \xmark               & \xmark                       & KRACK         &  \xmark   &  \xmark   &  \xmark                   &        \cmark             \\
\cite{OCVWisec2018}                         & \cmark                    & \cmark                       & C-MiTM              &  \cmark   &  \xmark   &        \xmark             &     \xmark                \\
\cite{mathywisec2020probeacon}                            & \cmark                    & \cmark                       & FBF         & \xmark    & \cmark    & \xmark                    &  \xmark  \\
\cite{shenasiaccs2024formal} & \xmark & \xmark & FragAttacks & \xmark & \xmark & \xmark & \cmark\\
\cite{mathyusenix2018woot} & \cmark & \xmark & DOS, MC, TSC & \xmark & \xmark & \cmark & \xmark \\
Our Proposed Work & \cmark & \cmark & Modified KRACK & \cmark & \cmark & \cmark & \cmark

\end{tblr}
}
}
\footnotesize{{MS: Modified Supplicant, MA: Modified Authenticator, MLA: MAC Layer Attacks, PA: Packet Analysis, FA: Formal Analysis, FBF: Forged Beacon Frames, MC: Memory Corruption, TSC: Timing Side Channel. }
\end{table}


The work in \cite{casusenix2020} has proposed to build up formal analysis framework of WPA2 so that certain attacks, like KRACK, on this protocol suite can be formally demonstrated and root cause for the same can be discovered. In particular, the work has shown that the attack is possible due to the lack of fresh replay counter at the supplicant.  
Similarly, the work in \cite{springerSTM2020rajiv} has theoretically shown that KRACK is also possible due to the lack of fresh PTK or GTK at the supplicant. 

The work in \cite{mathyusenix2021fragattack} has described an attack, called fragment attack (FragAttacks) with \emph{CVE-2020-24587} on WPA2/WPA3, which is due to the design flaw in the frame aggregation functionality that accepts fragments encrypted under different keys. Because of this flaw, an adversary being an Ch-MiTM can exfitrate supplicant data through vulnerable APs.
Consequently, the work in 
\cite{shenasiaccs2024formal} has built up a formal analysis framework in Tamarin prover and theoretically shows that fragment attack is also possible in WPA2 due to certain shortcomings in its specification, i.e., unprotected MAC header fields, rather than an implementation. 
Our solution can prevent attacks such as fragment attacks in WPA2/WPA3 by prohibiting the client from accepting fragments encrypted with different keys across two separate channels.



Table \ref{tab:relpre} shows a summary of comparisons with existing works that focus on prevention or  detection of KRACK \cite{urbi2020krack, agrawal2023checkshake, agrawal2025Comsnets, salah2023Krack}. 
The work in \cite{urbi2020krack}  proposes to create mutually authenticated APs and clients by using Physically Unclonable Functions (PUFs) and hence eliminate the possibility of rogue AP (one of the preconditions of KRACK). 
The works in \cite{agrawal2023checkshake, agrawal2025Comsnets, salah2023Krack} propose to use third party device and/or machine learning  to detect KRACK. 

Comparing the state-of-the-art, our proposed solution prevents the attacks like KRACK and FragAttacks, and does not require migration to WPA3 for legacy devices. 
None of the existing works has looked at any possibility of updating the existing WPA2 code base, and demonstrated the efficacy of any such approach as the one proposed in this paper.

\section{Conclusion}
\label{sec:conclusion}
We have addressed the problem of \emph{KRACK} on WPA2 without requiring to migrate to WPA3. 
We have proposed to include authenticated operating channel information, i.e., A-OCI, in the messages of 4WH in WPA2. 
A-OCI includes three pieces of information (20 bytes of signature, 2 bytes of channel frequency, and 1 byte of channel number) totaling 23 bytes is first included as part of RSNIE in \emph{M2}. 
We have implemented our proposed solution in the existing C code base of WPA2, specifically in \emph{wpa\_supplicant\_send\_2\_of\_4()} in ``wpa.c" file and \emph{ft\_check\_msg\_2\_of\_4()} in ``wpa\_auth.c" file for the supplicant and authenticator respectively. 
We have rebuilt the entire code base and executed it in our customized experimental setup. 
We have verified our proposed solution: i) empirically by inspecting Wi-Fi traffic, ii) formally by integrating rules and lemmas in Tamarin Prover, and iii) automatically testing \textit{CVE-2017-13077} using Greyhound fuzzer. 
The Wi-Fi traffic of A-OCI enabled 4WH shows that, if \emph{M2} carries a valid 43 bytes of RSNIE, then the handshake successfully completes; otherwise, deauthentication frames are seen. 
The newly added 9 rules and 8 lemmas in the existing Tamarin Prover framework shows that the proposed solution satisfies the integrity of channel, Nonce and Authentication, and secrecy of PTK and PMK. As part of our future works, we plan to integrate A-OCI in 4WH in the code base of WPA2 of other systems. 




\bibliographystyle{IEEEtran}
\bibliography{references}

\appendices

\end{document}